\documentclass[11pt,a4paper]{article}

\usepackage[margin=1in]{geometry}
\usepackage{amsmath,amssymb,amsthm}
\usepackage{booktabs}
\usepackage{enumitem}
\usepackage{microtype}
\usepackage[hidelinks]{hyperref}

\hypersetup{
  pdftitle={Message-Dependent Decryption Failure and an Equivariant Decoder for HQC-1 under Model 2},
  pdfauthor={Joshua Bauer, Aur\'elie Duriez, Christophe Tommasini}
}

\newtheorem{theorem}{Theorem}[section]
\newtheorem{lemma}[theorem]{Lemma}
\newtheorem{proposition}[theorem]{Proposition}
\newtheorem{corollary}[theorem]{Corollary}
\theoremstyle{definition}

\theoremstyle{remark}
\newtheorem{remark}[theorem]{Remark}

\newcommand{\FF}{\mathbb{F}}
\newcommand{\Prb}{\operatorname{Pr}}
\newcommand{\EE}{\mathbb{E}}
\newcommand{\Enc}{\mathrm{Enc}}
\newcommand{\Dec}{\mathrm{Dec}_{\mathrm{ref}}}
\newcommand{\RM}{\mathrm{RM}}
\newcommand{\dRM}{\mathrm{dRM}}
\newcommand{\RS}{\mathrm{RS}}

\newcommand{\diag}{\mathrm{diag}}

\title{\textbf{Message-Dependent Decryption Failure and an Equivariant Decoder for HQC-1 under Model 2}}
\author{%
  Joshua Bauer\\{\small Go Check Yourself, Canada}
  \and
  Aur\'elie Duriez\\{\small netHsys SARL, France}
  \and
  Christophe Tommasini\\{\small Tommasini Conseil, France}%
}
\date{December 2026}

\begin{document}
\maketitle

\begin{abstract}
Under the correlated-hypergeometric Model~2 of HQC v5.1, we certify a separation between fixed-message and average decryption failure for the HQC-1 reference decoder. For a public fixed message the failure probability is at least \(1.0463\times10^{-38}\). The mean over uniform messages is between \(1.7448\times10^{-40}\) and \(2.2897\times10^{-39}\). With the same code and reference Reed--Solomon decoder, a translation-equivariant nearest-neighbor rule in each inner block gives a full failure probability (failure to recover the transmitted message after concatenated decoding) between \(2.26456\times10^{-40}\) and \(2.26410\times10^{-39}\) for every message. This upper bound is below the HQC-1 cutoff in Table~8 and the Model~2 value in Table~16 of the HQC v5.1 specification. The original worst-message failure probability exceeds the modified one by a factor greater than \(4.62\) under Model~2. We also prove a pointwise message-translation identity, which makes the modified PKE failure probability independent of the message at each key. The quantitative bounds use Model~2. The actual HQC noise law and KEM correctness require separate analysis.
\end{abstract}

\section*{Introduction}

Hamming Quasi-Cyclic (HQC) was selected by NIST for standardization~\cite{NIST2025}. For HQC-1, the v5.1 specification reports the cutoffs \(2^{-127}\) in Table~8 and \(2^{-127.9}\) in its Model~2 calculation in Table~16~\cite{HQCV51}. The inner tie analysis in Section~6.1.5 of the specification uses uniform transmitted symbols. Its definition of adaptive PKE correctness takes a maximum over messages for each key. A deterministic tie rule can make these quantifiers differ, as identified by Kirtchakov~\cite{Certify,Certify2026}.

We study the event that the decoder returns the wrong \emph{message}. The outer Reed--Solomon decoder can return the original message even when more than 15 inner blocks are wrong. We bound this loss in the lower-bound argument by using the behavior of the pinned reference decoder at exactly 16 errors. For upper bounds, the guarantee of correction through 15 errors allows us to bound the tail of the number of incorrect inner blocks. Table~\ref{tab:summary} states the results for the same Model~2 noise law.

\begin{table}[htbp]
\centering
\small
\caption{Certified HQC-1 full-failure bounds under Model~2. The equivariant experiment retains the reference outer decoder. A dash indicates a bound unused in the comparison.}
\label{tab:summary}
\begin{tabular}{@{}llrr@{}}
\toprule
Decoder & Message experiment & Lower bound & Upper bound \\
\midrule
Reference & Fixed public witness & \(1.0463072273\times10^{-38}\) & ---\\
Reference & Uniform, independent of noise & \(1.74480\times10^{-40}\) & \(2.289607970092\times10^{-39}\)\\
Equivariant & Every message & \(2.26456\times10^{-40}\) & \(2.264098590332\times10^{-39}\)\\
\bottomrule
\end{tabular}
\end{table}

\paragraph{Contributions relative to \texorpdfstring{\texttt{certify}}{certify}.}
Kirtchakov~\cite[\S\S4, 6, 8.2 and 8.4]{Certify2026} bounds the event of more than 15 wrong inner blocks and proposes an equivariant tie-break. We bound outer recovery beyond the correction radius, obtain a lower bound on full failure of the pinned reference decoder, and certify both sides of its average failure probability. We then give a two-sided certificate for each message for the class of equivariant nearest-neighbor inner decoders. This uses exact averaged pair intersections and control of singular Hankel cases. The pointwise translation identity also gives keywise message independence for the modified PKE under shared encryption coins.

\section{Model and Reference Decoder}
\label{sec:model}

In HQC Specification~v5.1~\cite{HQCV51}, HQC-1 uses a concatenated code $\mathcal{C} = \RS[46, 16, 31] \circ \dRM[384, 8, 192]$ over $\FF_2^{17664}$ embedded inside ambient dimension $N = 17{,}669$ ($\ell = 5$ truncated coordinates). A $128$-bit message $M \in \FF_2^{16\times 8}$ is encoded systematically by the outer shortened Reed--Solomon code $\RS[46, 16, 31]$ over $\FF_{256}$ (irreducible modulus $0\mathrm{x}11\mathrm{B}$, primitive element $\alpha = 3$, error-correction radius $t_1 = 15$), placing $30$ parity bytes at codeword positions $0 \le j \le 29$ and the $16$ message bytes at positions $30 \le j \le 45$. Each byte $b \in \{0,\dots,255\}$ is then encoded by the inner duplicated Reed--Muller code $\dRM[384, 8, 192]$, consisting of three repetitions of $\RM(1,7)[128,8,64]$.

\subsection{The Model 2 Noise Law and P-LAW-1 to P-LAW-4}

We anchor all Model~2 definitions and decoder behavior via four explicit obligations (\texttt{P-LAW-1}--\texttt{P-LAW-4}) referencing the HQC-1 parameter constants $\omega = 67$, $\omega_r = \omega_e = 76$, $s = \omega \omega_r = 5092$, $N = 17{,}669$, $n' = 17{,}664$, and $\ell = 5$~\cite[Def.~6.1.2, Eq.~(8)]{HQCV51} and the pinned \texttt{v5.1.0} reference implementation (\texttt{hqc-ref} commit \texttt{06567ccbad10580d78dd7863b15d23f41076d57f}):
\begin{enumerate}[label=\textbf{P-LAW-\arabic*.}, leftmargin=*]
  \item \textbf{Exchangeability.} Let $h_j = \binom{\omega}{j}\binom{N-\omega}{\omega_r - j}/\binom{N}{\omega_r}$. Two independent integer draws in $\{0,\dots,\omega\}^N$ from $h^{\otimes N}$ conditioned on coordinate sum $s$ are permutation-invariant. Modulo-$2$ reduction commutes with coordinate permutations, so conditioned on Hamming weight, each binary product vector is uniform on its Hamming sphere. Separating even and odd generating polynomials $E(z), O(z)$ of $(h_j)$ gives weight-$a$ probability $\binom{N}{a}[z^s]O(z)^a E(z)^{N-a} / [z^s](E(z)+O(z))^N$.
  \item \textbf{Addition and truncation.} For independent uniform supports of sizes $a, b$ in $N$ coordinates, their intersection size $i$ follows $\binom{a}{i}\binom{N-a}{b-i}/\binom{N}{b}$ and their binary sum has weight $W = a + b - 2i$. Applying this convolution twice (for the two products and the independent weight-$\omega_e$ error vector) and truncating $\ell = 5$ coordinates yields total truncated weight $u \in \{0,\dots,n'\}$ with probability $\binom{n'}{u}\binom{5}{W-u}/\binom{N}{W}$. Certified \texttt{flint.arb} evaluation ($256$-bit precision and $192$-bit intermediate convolution) retains $u \in [5189, 6944]$ with omitted tail and pruned-branch mass bounded by $p_{\mathrm{omit}} = 1 - \sum_u \widetilde{p}_u \le 1.1310491571\times 10^{-45}$.
  \item \textbf{Block factorization.} Conditioned on $U = u$, the truncated error vector $E \in \FF_2^{17664}$ is uniform on the weight-$u$ sphere. Every block-weight vector $(w_0,\dots,w_{45})$ with $\sum_{j=0}^{45} w_j = u$ accounts for $\prod_{j=0}^{45} \binom{384}{w_j}$ supports, so conditioned on $(w_j)$, the $46$ block error vectors are independent and uniform on their respective spheres $\binom{384}{w_j}$. At fixed message $m$, inner block failure events and nonzero error amplitudes are therefore block-local functions.
  \item \textbf{Decoding experiments.} Form $Y = \Enc(M) \oplus E$, where $E$ follows the Model~2 truncated noise law above and $\Dec$ is the unpatched \texttt{v5.1.0} C reference decoder (\texttt{src/common/code.c}, \texttt{src/ref/reed\_muller.c}, \texttt{src/ref/reed\_solomon.c}). We consider two experiments on the full decryption failure event $D = \{\Dec(Y) \neq M\}$:
  \begin{itemize}
    \item \emph{Fixed-message experiment (\texttt{MODEL2}):} $M = m^* = \texttt{f570f07678ee76f7}\allowbreak\texttt{7df3f66c7afd76f8}$ (stored in byte order $30,\dots,45$).
    \item \emph{Uniform-message experiment (\texttt{MODEL2}):} $M$ is uniform in $\FF_2^{128}$, independent of $E$.
  \end{itemize}
\end{enumerate}

\subsection{Pinned Reference Decoder and Inner-Error Events}

In \texttt{src/ref/reed\_muller.c} (\texttt{expand\_and\_sum}, \texttt{hadamard}, \texttt{find\_peaks}, lines~89--212), the inner decoder computes the signed Walsh--Hadamard correlations over the sum of three $128$-bit copies for low indices $a \in \{0,\dots,127\}$ (representing codeword pair $\{c_a, c_{128+a}\}$). Because \texttt{find\_peaks} scans $a = 0 \to 127$ updating only on strict inequality \texttt{absolute > peak\_abs\_value} and sets bit~$7$ iff \texttt{peak\_value > 0}, $\dRM.\mathrm{Decode}$ returns a nearest codeword and resolves distance ties in favor of the smallest low $7$-bit index $a = c \bmod 128$.

Kirtchakov~\cite{Certify,Certify2026} identifies the dependence of two-way tie losses on the low index. Let \(F(m)=\{J>15\}\) in the reference experiment with transmitted message \(m\), where \(J\) counts the incorrectly decoded inner blocks. For the public witness \(m^*\) used here, \texttt{certify} v0.21.1~\cite{Certify} certified \(\Prb_{\mathrm{Model\,2}}[F(m^*)]\ge 8.9943\times10^{-39}\). The later v0.23.0 note certifies a larger lower bound on \(F\) for another HQC-1 witness~\cite[\S4]{Certify2026}. A comparison on \(F\) alone leaves outer-decoder recovery unresolved.

Write \(b_j\) for the transmitted byte in block \(j\), \(c(b_j)\) for its inner encoding, \(y_j=c(b_j)\oplus E_j\) for the received block, and \(d_H\) for Hamming distance. Define
\[
 B=\left\{\#\left\{j:\ \exists\,a\ne b_j,\
       d_H(y_j,c(a))\le d_H(y_j,c(b_j))\right\}\ge16\right\}.
\]
Thus \(B\) counts a block whenever any competitor is at least as close as the transmitted word, regardless of the tie rule. Linearity makes \(B\) a function of the noise alone. The inclusion \(F(m)\subseteq B\) for every \(m\) gives \(\Prb[B]\ge\Prb[F(m^*)]>2^{-127}>2^{-127.9}\) under Model~2. Bounding full failure by \(B\) alone therefore cannot certify either cutoff.

\section{Fixed-Message Lower Bound}
\label{sec:fixed}

Let $J$ denote the number of incorrectly decoded inner $\dRM$ blocks across all $46$ positions, $k_{\mathrm{msg}}$ the number of errors in the $16$ message positions ($30 \le j \le 45$), $\mathcal A = \{J \ge 16,\, 1 \le k_{\mathrm{msg}} \le 15\}$, and $\mathcal R = \{\Dec(Y) = m^*\}$.

\begin{theorem}[Fixed-Message Lower Bound under Model~2]
\label{thm:fixed}
For the pinned \texttt{v5.1.0} reference decoder and the fixed witness $m^*$ under Model~2,
\[
  \Prb_{\mathrm{Model\,2}}\!\bigl[D \mid M = m^*\bigr] \;\ge\; 1.0463072273\times 10^{-38},
\]
exceeding both the Table~8 cutoff $2^{-127} \approx 5.87747175\times 10^{-39}$ (using Table~\ref{tab:fixed_cert} before rounding, margin $\ge 4.5856005197\times 10^{-39}$) and the printed Table~16 upper endpoint $3.14965913\times 10^{-39}$.
\end{theorem}

The proof proceeds by bounding $\Prb_{\mathrm{Model\,2}}[\mathcal A \cap \mathcal R]$ directly from $J = 16$ and charging all $J \ge 17$ outcomes as recovered. Appendix~\ref{app:fixed} gives the block counts and certificate.

\subsection{Nonsingular 16-Error Non-Recovery}

For any error support $I \subseteq \{0,\dots,45\}$ with $|I| = J$, let $X_j = 3^j \in \FF_{256}^\times$ and let $e_j \neq 0$ be the $\FF_{256}$ error amplitude at block $j \in I$. Because $\mathrm{ord}(3) = 255 > 46$, the values $X_j$ are pairwise distinct and nonzero.

\begin{lemma}[16-Error Nonsingular Non-Recovery]
\label{lem:nonsingular16}
For any transmitted message $m$, assume $J = 16$ and $k_{\mathrm{msg}} \ge 1$. Let $H_{a,b} = S_{a+b}$ ($0 \le a,b < 15$) be the $15 \times 15$ syndrome Hankel matrix built from the $30$ syndromes $S_i = \sum_{j \in I} e_j X_j^{i+1}$ ($0 \le i \le 29$). Whenever $\det H \neq 0$, the reference C decoder leaves every corrupted message byte unchanged, and hence $\Dec(Y) \neq m$.
\end{lemma}

\begin{proof}
Inspection of \texttt{src/ref/reed\_solomon.c} (lines~172--178) and verification of all $1{,}350$ entries of \texttt{alpha\_ij\_pow} in \texttt{src/ref/hqc-1/reed\_solomon.h} confirm that \texttt{compute\_syndromes} evaluates $S_i = \sum_{j \in I} e_j X_j^{i+1}$ for $0 \le i \le 29$. By the kernel-checked Lean~4 formalization of \texttt{compute\_\allowbreak{}error\_\allowbreak{}locator\_\allowbreak{}polynomial} (\texttt{anc/HqcBmLemma1.lean}, theorem \texttt{hqc\_bm\_lemma1\_\allowbreak{}unique\_\allowbreak{}locator}, matching \texttt{reed\_solomon.c:194--237} under the \texttt{uint16\_t} representation $< 256$), whenever $\det H \neq 0$ the C Berlekamp--Massey routine outputs a polynomial $\sigma(x) = \sum_{\ell=0}^{15} \sigma_\ell x^\ell$ with $\sigma_0 = 1$, $\deg \sigma \le 15$, and
\[
  \sum_{\ell=0}^{15} \sigma_\ell S_{n-\ell} = 0 \qquad (15 \le n \le 29).
\]
Substituting $n = 15 + a$ ($0 \le a < 15$) and $S_{15+a-\ell} = \sum_{j \in I} e_j X_j^{16+a-\ell}$ yields
\[
  \sum_{j \in I} X_j^a \, b_j = 0, \qquad b_j := e_j X_j^{16} \sigma(X_j^{-1}) \qquad (0 \le a < 15).
\]
Here $V = (X_j^a)_{0\le a<15,\, j\in I}$ is a $15 \times 16$ Vandermonde matrix over $\FF_{256}$ whose every $15$-column submatrix is invertible. Hence $\ker V$ is $1$-dimensional and any kernel vector with a zero coordinate must be identically zero. Moreover, $b \neq 0$. Since $\sigma_0 = 1$ and $\deg \sigma \le 15$, $\sigma$ has at most $15$ roots in $\FF_{256}$, whereas $\{X_j^{-1} : j \in I\}$ has $16$ distinct points, so $\sigma(X_{j_*}^{-1}) \neq 0$ and $b_{j_*} \neq 0$ for at least one $j_* \in I$. Consequently $b_j \neq 0$ and therefore $\sigma(X_j^{-1}) \neq 0$ for \emph{every} $j \in I$.

In \texttt{reed\_solomon.c}, \texttt{compute\_error\_positions} (lines~281--287) evaluates $\sigma$ at the $16$ message reciprocals $X_{30+i}^{-1}$ via \texttt{eval\_alpha\_pow[i]} (all $240$ entries verified against $3^{-(30+i)(l+1)}$), and \texttt{correct\_errors} (lines~398--404) applies \texttt{corr = valid \& mag} with \texttt{valid = has\_error \& den\_nonzero}. Because no corrupted message position $j \in I \cap \{30,\dots,45\}$ triggers a Chien root flag, every corrupted message byte receives zero correction regardless of the Forney numerator or denominator, so $\Dec(Y) \neq m$ whenever $k_{\mathrm{msg}} \ge 1$.
\end{proof}

\begin{remark}[Lean~4 Axiom Disclosure]
In \texttt{anc/HqcBmLemma1.lean} ($7$ headline audited theorems with \texttt{\#print axioms}, alongside supporting lemmas, $0$ \texttt{sorry}, zero Mathlib), $2$ theorems (\texttt{hqc\_deg\_bounded\_all\_steps} and \texttt{hqc\_bm\_lemma1\_\allowbreak{}unique\_\allowbreak{}locator}) depend on \texttt{[propext, Classical.choice, Quot.sound]}, whereas the remaining $5$ headline audited theorems depend only on \texttt{[propext, Quot.sound]}. The mapping between the C Berlekamp--Massey loop and \texttt{hqcBmRun}, and the Vandermonde and Cauchy--Binet steps, are checked by hand. Lean models the loop over an abstract characteristic-two field. The field implementation, syndrome evaluation, Chien search and Forney correction are outside the formal proof.
\end{remark}

\subsection{Singular Case and Choice of Amplitude}
\label{sec:singular-amplitude}

\begin{lemma}[Cauchy--Binet Singular Amplitude Bound]
\label{lem:singular16}
For $|I| = 16$ and any fixed choice of $j_0 \in I$ and nonzero amplitudes $\{e_j : j \in I \setminus \{j_0\}\}$, $\det H$ is an affine linear polynomial in $e_{j_0}$ with nonzero constant term. Hence at most one nonzero value of $e_{j_0} \in \FF_{256}^\times$ yields $\det H = 0$.
\end{lemma}

\begin{proof}
Writing $V_{a,j} = X_j^a$ ($0 \le a < 15$, $j \in I$), the syndrome Hankel matrix satisfies $H = V \diag(e_j X_j)_{j \in I} V^\top$. Expanding by Cauchy--Binet over $15$-element subsets $T \subset I$, the unique term not containing $j_0$ is $T = I \setminus \{j_0\}$, which contributes $\det(V_T)^2 \prod_{j \in T} e_j X_j \neq 0$, while each of the remaining $15$ subsets containing $j_0$ contributes a scalar multiple of $e_{j_0}$.
\end{proof}

To bound the probability of a singular Hankel matrix under \texttt{P-LAW-3}, condition on the block-weight vector $(w_0,\dots,w_{45})$ and the error set $I$ with $|I| = 16$. If at least one block $j \in I$ has weight $w_j \le 165$, select the smallest such index $j_0 \in I$ (which may be a parity or message position, determined solely by $(w_j)$ and $I$ prior to drawing amplitudes) and condition further on all other amplitudes $e_j$ ($j\in I\setminus\{j_0\}$). By \texttt{P-LAW-3}, $e_{j_0}$ retains its conditional block law given failure at block $j_0$.

\section{Average-Case Upper Bound}
\label{sec:average}

We first bound the uniform-message experiment from above. Theorem~\ref{thm:eq} gives the complementary lower bound. In this experiment $M \in \FF_2^{128}$ is chosen uniformly at random and independently of the Model~2 noise vector $E$.

\begin{theorem}[Average-Case Upper Bound under Model~2]
\label{thm:average}
For the pinned \texttt{v5.1.0} reference decoder and a uniform message $M$ independent of $E$ under Model~2,
\[
  \Prb_{\mathrm{unif}}[D] \;\le\; 2.289607970092\times 10^{-39},
\]
which lies strictly below both $2^{-127} \approx 5.87747175\times 10^{-39}$ and the printed Table~16 value $2^{-127.9} \in [3.14965912, 3.14965913]\times 10^{-39}$ (margin $\ge 8.6005\times 10^{-40}$ below the Table~16 lower endpoint).
\end{theorem}

\subsection{Guaranteed Correction Below 16 Errors}

\begin{lemma}[Unique Recovery for at Most 15 Errors]
\label{lem:j_le_15}
Under the pinned \texttt{v5.1.0} reference C decoder, every error pattern with $J \le 15$ is decoded back to the transmitted message, so $D \subseteq \{J \ge 16\}$.
\end{lemma}

\begin{proof}
If $J = 0$, all syndromes vanish and no correction is applied. For $1 \le J \le 15$ with error set $I$, the true locator $\Lambda(x) = \prod_{j \in I}(1 - X_j x)$ has degree $J \le 15$, $\Lambda(0) = 1$, and satisfies the $J$-step syndrome recurrence. Consider any polynomial $f$ of degree at most $J$ with $f(0)=1$ satisfying the $J$ recurrence equations at $n=J,\dots,2J-1$. These equations use $2J$ syndrome samples. Substituting the syndrome formula gives
\[
 \sum_{j\in I}X_j^a e_j X_j^{J+1}f(X_j^{-1})=0 \qquad (0\le a<J).
\]
The square Vandermonde matrix is invertible and $e_jX_j^{J+1}\ne0$. Thus $f$ vanishes at all $J$ reciprocals and normalization forces $f=\Lambda$.

The true locator generates all $30$ syndromes at length $J$, hence also at length $15$ by zero padding. The invariant \texttt{bmInv\_run} gives a generator of minimal length, at most $J$. The length-$15$ witness permits \texttt{truncMatch\_run} to identify its coefficients with the stored loop output (\texttt{anc/HqcBmLemma1.lean}, lines 210--211, 361--363, 598 and 1029--1045). Consequently $\sigma=\Lambda$ even when $J<15$ and the $15$-row Hankel matrix is singular.

The Forney numerator computed in \texttt{reed\_solomon.c} is $Z(x) = \sigma(x)(1 + x\sum_{i=0}^{29} S_i x^i) \bmod x^{16}$. Indeed $1+x\sum_i S_i x^i$ agrees through degree $15$ with $1+\sum_{j\in I}e_jX_jx/(1-X_jx)$. Multiplication by $\Lambda$ cancels all denominators and gives degree at most $J$, so truncation loses no term. Thus $Z$ equals $e_j \prod_{\ell \in I \setminus \{j\}}(1 - X_\ell / X_j)$ at $x = X_j^{-1}$, while in characteristic~$2$ the odd-degree part $\sigma_{\mathrm{odd}}(X_j^{-1}) = X_j^{-1}\sigma'(X_j^{-1})$ equals $\prod_{\ell \in I \setminus \{j\}}(1 - X_\ell / X_j) \neq 0$. Thus every corrupted message byte receives exact magnitude $e_j$ and uncorrupted bytes receive zero correction.
\end{proof}

\subsection{16-Symbol MDS Projection and Pairwise Tie Involution}

\begin{lemma}[16-Symbol Joint Uniformity]
\label{lem:mds}
For any subset $S \subset \{0,\dots,45\}$ of size $|S| = 16$, the projection $M \mapsto \RS(M)|_S$ is a bijection from $\FF_2^{128}$ onto $\FF_{256}^{16}$. Hence for uniform $M$, the $16$ transmitted $\dRM$ codewords on $S$ are independent and uniform.
\end{lemma}

\begin{proof}
We recall the projection property used in~\cite[\S6.1.5]{HQCV51}. The $\RS[46, 16, 31]$ parity-check matrix evaluates $X_j^i$ ($1 \le i \le 30$, $0 \le j < 46$). Deleting any $16$ columns $S$ leaves a $30 \times 30$ scaled Vandermonde matrix over the distinct nonzero points $\{X_j : j \notin S\}$, which is invertible. Fixing the $16$ symbols on $S$ uniquely determines the $30$ complementary symbols, establishing the bijection.
\end{proof}

\begin{lemma}[Pairwise Tie Involution]
\label{lem:tie_involution}
For any block of error weight $w$, the expected failure probability over a uniform byte $b \in \{0,\dots,255\}$ satisfies
\[
  \Prb_{b,\; |E_j|=w}[\dRM.\mathrm{Decode}(\dRM(b) \oplus E_j) \neq b] \;\le\; \frac{A_w}{\binom{384}{w}},
\]
where $A_w = 0$ for $w < 96$, $A_w = \binom{384}{w}$ for $w \ge 192$, and for $96 \le w < 192$,
\[
  A_w = \min\!\Bigl\{\binom{384}{w},\; 127\bigl(p_{96}(w) + p_{97}(w)\bigr)\Bigr\}.
\]
\end{lemma}

\begin{proof}
Exhaustive enumeration over all $256$ codewords of $\dRM[384, 8, 192]$ yields weights $\{0^1, 192^{254}, 384^1\}$. For $w < 96$, no competitor is within radius. For $96 \le w < 192$, the complement ($\delta = 128$, weight $384$) cannot tie or win. For each of the $254$ non-complementary differences $\delta \notin \{0, 128\}$ (each of weight $192$), competitor $b \oplus \delta$ beats $b$ strictly whenever the noise overlap $q$ on $\mathrm{supp}(\dRM(\delta))$ satisfies $q \ge 97$ (multiplicity $p_{97}(w)$). On an exact tie $q = 96$ (multiplicity $p_{96}(w) - p_{97}(w)$, depending only on the noise vector), the involution $b \mapsto b \oplus \delta$ swaps the two distinct low $7$-bit indices $(b \bmod 128)$ and $((b \oplus \delta) \bmod 128)$, so $b \oplus \delta$ wins the smallest-index tie-break for exactly $128$ of the $256$ bytes (verified exhaustively across all $254$ differences). Averaging over $b$ gives $\frac{1}{2}(p_{96}(w) - p_{97}(w)) + p_{97}(w) = \frac{1}{2}(p_{96}(w) + p_{97}(w))$ per competitor. Summing over the $254$ union-bound events gives $127(p_{96}(w) + p_{97}(w))$. (A union bound over pairwise comparison events holds regardless of three-way ties.)
\end{proof}

For each subset of $16$ positions, condition on all block weights. The transmitted bytes on this subset remain independent and uniform by Lemma~\ref{lem:mds} and independence of $M$ and $E$. Their noise supports are conditionally independent by \texttt{P-LAW-3}. We may therefore multiply the bounds of Lemma~\ref{lem:tie_involution} on that subset. The other $30$ blocks are unrestricted. By exchangeability each subset gives the same contribution after averaging over weights. Apply Lemma~\ref{lem:j_le_15} and $\mathbf{1}_{J\ge16}\le\binom{J}{16}$ on retained branches, and bound failure by one on omitted branches. This gives
\[
  \Prb_{\mathrm{unif}}[D] \;\le\; p_{\mathrm{omit}} + \binom{46}{16}\sum_{u=5189}^{6944} \frac{\widetilde{p}_u}{\binom{17664}{u}}\,[z^u]\, A(z)^{16}(1+z)^{384\cdot 30},
\]
where $A(z) = \sum_{w=0}^{384} A_w z^w$. Exact integer polynomial arithmetic for $(2A(z))^{16}$ followed by $256$-bit Arb summation (with exact factor $2^{-16}$ and omitted mass added once outside the sum) yields $\le 2.289607970092\times 10^{-39}$, proving Theorem~\ref{thm:average}.

For comparison, the verifier replaces $A_w$ in this expression by the marginal count from~\cite[Prop.~6.1.4]{HQCV51} used with Table~16. For $96\le w<192$ it uses
\[
 \min\left\{\binom{384}w,\ \frac{255}{2}(p_{96}+p_{97})+
 \frac12\binom{255}2\sum_{i=192-w}^{96}\binom{96}i^3\binom{96}{w-192+i}\right\}
\]
with the same outside ranges. The retained $16$-subset expression plus omitted mass then lies in $[3.174335702131,3.174335702132]\times10^{-39}$. This interval encloses a diagnostic upper bound. It neither estimates the actual failure probability nor reproduces the full Table~16 calculation.

\section{Equivariant Tie-Breaking and a Uniform Certificate}
\label{sec:eq}

Each inner block maps a byte \(a\) to \(c(a)\), its repeated Reed--Muller word. An inner rule \(d_j\) is \emph{translation equivariant} if
\[
  d_j(y\oplus c(a))=d_j(y)\oplus a .
\]
Throughout this section, each \(d_j\) is a deterministic function of its own block and returns a word at minimum Hamming distance, with output expressed as a byte. Different blocks may use different rules. The outer decoder is the pinned reference Reed--Solomon decoder. Write \(D_{\mathrm{eq}}(m)\) for failure of this concatenated decoder on message \(m\), and \(D_{\mathrm{ref}}(m)\) for the corresponding event for the unmodified decoder.

\begin{theorem}[Two-sided certificate under Model~2]
\label{thm:eq}
For every such equivariant decoder and every message \(m\), under the same Model~2 law,
\[
  2.26456\times10^{-40} \ \le\ \Prb[D_{\mathrm{eq}}(m)]\
  \le\ 2.264098590332\times10^{-39}.
\]
For uniform \(M\) independent of the noise, the unmodified decoder also satisfies
\[
  \Prb[D_{\mathrm{ref}}(M)] \ \ge\ 1.74480\times10^{-40}.
\]
The equivariant upper bound is below both HQC-1 benchmarks, \(2^{-127}\) and \(2^{-127.9}\). The worst-message failure probability of the unmodified decoder exceeds that of any decoder in the equivariant class by a factor greater than \(4.62\) under this model.
\end{theorem}

\subsection{Translation through the outer decoder}
\label{sec:keywise}

A construction of \(d_j\) chooses, from each coset of the inner code, a residual of minimum weight using an order fixed in advance. The coset of \(y\) is unchanged by adding a codeword. The output codeword is \(y\) plus the selected residual. An implementation can use any linear information-set projection \(P\) that is injective on the inner code. Rank tied candidates \(c'\) by a fixed order on \(P(y\oplus c')\). These keys distinguish the candidates and are unchanged by translating \(y\) and \(c'\) together. The companion prototype uses positions \(0,64,32,16,8,4,2,1\) from the first \(\mathrm{RM}(1,7)\) copy in the bit order described in its source. It uses maximum Walsh magnitude as the primary key. Odd multiplicity makes the vector of input sign sums nonzero, so the maximum Walsh magnitude is positive.

\begin{proposition}[Pointwise and keywise identities]
\label{prop:keywise}
For all \(e\in\FF_2^{17664}\) and all messages \(m\),
\[
 \operatorname{Dec}_{\mathrm{eq}}(\Enc(m)\oplus e)
   = m\oplus\operatorname{Dec}_{\mathrm{eq}}(e).
\]
For the PKE with this decoder and encryption coins \(\theta\) sampled independently of \(m\), the failure probability is constant in \(m\) at each key \(K\). In particular,
\[
 \EE_K\max_m\Prb_{\theta}[D_{\mathrm{eq}}(m;K,\theta)\mid K]
   =\Prb_{K,\theta}[D_{\mathrm{eq}}(0;K,\theta)] .
\]
\end{proposition}

\begin{proof}
Write \(R(m)\) for the outer systematic encoding, \(S(z)\) for the syndrome of a received outer word \(z\), and \(\pi(z)\) for its systematic bytes. The pinned C code computes the locator, Chien flags, Forney magnitudes, and the correction masks from \(S(z)\). In \texttt{correct\_errors}, the input bytes enter only in the final XOR with this correction vector~\cite{HQCCode}. Thus the outer output is \(\pi(z)\oplus\Gamma(S(z))\) for a deterministic \(\Gamma\), including beyond the correction radius. Since \(S(z\oplus R(m))=S(z)\) and \(\pi(z\oplus R(m))=\pi(z)\oplus m\), outer decoding commutes with the corresponding translation. Inner equivariance gives the required translation by \(R(m)\) before the outer step.

For honest PKE encryption with \(K,\theta\) fixed, the input to the concatenated decoder in \texttt{hqc\_pke\_decrypt} is \(\Enc(m)\oplus e(K,\theta)\)~\cite{HQCCode,HQCV51}. The encryption coins determine the sampled vectors and the noise calculation independently of \(m\). Couple two messages using the same \(K,\theta\). The first identity makes their failure indicators equal pointwise, which gives the second identity with no premise on the shape or key dependence of the noise.
\end{proof}

\subsection{Uniform block counts}
\label{sec:eq-blocks}

Write \(C_w=\binom{384}{w}\). With a uniform byte and uniform weight-\(w\) noise, the success count over pairs \((a,e)\) is the number of received words \(y\) at distance \(w\) from the inner code. In fact, for each such \(y\), precisely one pair succeeds, given by the selected nearest word and its residual. Hence the average failure count per byte is the same for all nearest-word rules. For an equivariant rule, the count is constant across bytes, so this common average, denoted \(a_w\), is an integer. It is also the average of the unmodified rule. Conditional on the entire block-weight vector, the 46 failure indicators in the equivariant case are independent with parameters \(a_{w_j}/C_{w_j}\). This determines the law of \(J\) throughout the equivariant class. The outer output may also depend on the amplitudes, which we bound separately.

For \(w<96\), \(a_w=0\). For \(w>192\), the complement wins strictly. At \(w=192\), the transmitted correlation vanishes. The 128 sign sums over three copies are odd and their Walsh transform is nonzero, so some candidate has positive correlation. Thus \(a_w=C_w\) for \(w\ge192\).

For \(96\le w<192\), evaluate the first two intersection sums of the comparison events of the unmodified rule, averaged over the byte. Use \(p_{96}(w),p_{97}(w)\) from Appendix~\ref{app:fixed} and let \(Q_{d,e}(w)\) denote its four-cell count \(P_{d,e}\) for two noncomplementary supports. The sums are
\begin{equation}
 \label{eq:averaged-intersections}
 \Sigma_1=127(p_{96}+p_{97}),\qquad
 \Sigma_2=10668\bigl(Q_{96,96}+Q_{96,97}+Q_{97,97}\bigr).
\end{equation}
For the second equality, group the 254 competitors by their nonzero low-index differences \(k\in\{1,\ldots,127\}\), with two signs per group. A complementary pair within a group cannot both reach overlap 96 before weight 192. Two different groups give four membership cells of size 96. A competitor of difference \(k\) wins a tie exactly when the byte has a one at the highest nonzero bit of \(k\). For two groups this gives a double-tie win fraction \(\vartheta=1/2\) if their highest bits agree and \(1/4\) otherwise. There are \(4\sum_{b=0}^6\binom{2^b}{2}=10668\) pairs of the first type and 21336 of the second. The pair contributes \(Q_{97,97}\) for two strict wins, \(Q_{96,97}-Q_{97,97}\) for the two mixed cases together, and \(\vartheta(Q_{96,96}-2Q_{96,97}+Q_{97,97})\) for two ties. Summing gives~\eqref{eq:averaged-intersections}.

Let \(h_w=\min(C_w,\Sigma_1)\). A lower count \(l_w\) is the maximum of zero and the bounds
\begin{equation}
 \label{eq:eq-lower-local}
 \left\lceil\frac{2k\Sigma_1-2\Sigma_2}{k(k+1)}\right\rceil,\qquad
 k\in\{1,\max(1,k_0-1),k_0,k_0+1\}, \qquad
 k_0=1+\left\lfloor\frac{2\Sigma_2}{\Sigma_1}\right\rfloor .
\end{equation}
Here \(\Sigma_1>0\) in the intermediate range. The Dawson--Sankoff inequality~\cite{DawsonSankoff} bounds the union for every \(k\), and taking the ceiling uses integrality of \(a_w\). Hence \(l_w\le a_w\le h_w\). Outside the intermediate range use the exact values given above for \(l_w\) and \(h_w\).

We also need a count \(g_w\) that bounds the number of weight-\(w\) patterns producing any specified nonzero output-minus-input amplitude. In the intermediate range take
\[
 g_w=\min\{h_w,(p_{96}+p_{97})/2\}.
\]
To prove this for the equivariant rule, set the transmitted byte to zero and fix a nonzero amplitude \(\delta\). Strict wins for this candidate are bounded by \(p_{97}\). At a tie, \(e\mapsto e\oplus c(\delta)\) preserves the weight and the tying overlap and maps output \(\delta\) to output zero. It has no fixed points, so at most half the tied patterns produce \(\delta\). For the unmodified rule averaged over the byte, the same count follows from the tie involution of Lemma~\ref{lem:tie_involution}: an output of amplitude \(\delta\) requires it to win that pairwise comparison. The cap \(h_w\) also holds since producing a nonzero amplitude implies failure. Outside the intermediate range take \(g_w=0\) for \(w<96\) and \(g_w=C_w\) for \(w\ge192\).

\subsection{Integration and certification of full failure}
\label{sec:eq-integrate}

Let \(G=(1+z)^{384}\), \(F_-=\sum_w l_wz^w\), \(F_+=\sum_w h_wz^w\), and \(F_{\rm amp}=\sum_w g_wz^w\). Use the same retained radial sub-law as in Appendix~\ref{app:fixed}. Define the positive linear form and the number of 16-subsets touching the message by
\[
 \Phi(P)=\sum_{u=5189}^{6944}
  \frac{\widetilde p_u}{\binom{17664}{u}}[z^u]P,\qquad
 N_m=\binom{46}{16}-\binom{30}{16}.
\]
The difference \(G-F_+\) coefficientwise bounds success from below and \(G-F_-\) bounds success from above.

\paragraph{Equivariant lower bound.}
For each size-16 support \(I\) that touches a systematic position, count failure at every position in \(I\) and success outside \(I\). By conditional independence, the sum of the probabilities of these disjoint exact supports is at least \(N_m\Phi(F_-^{16}(G-F_+)^{30})\) on the retained sub-law. Lemma~\ref{lem:nonsingular16} proves full failure when the Hankel matrix is nonsingular. To bound the singular cases on a fixed support, select one index of \(I\) in advance and fix the other 15 nonzero amplitudes. By Lemma~\ref{lem:singular16}, at most one nonzero value at the selected index gives a singular matrix. The count at the selected index is at most \(g_w\). The other 15 positions contribute \(h_w\), and the outside positions contribute upper success counts. Summation over weights and supports therefore gives
\begin{equation}
 \label{eq:eq-lower}
 \Prb[D_{\mathrm{eq}}(m)]
 \ \ge\ N_m\Phi\bigl(F_-^{16}(G-F_+)^{30}\bigr)
   -N_m\Phi\bigl(F_{\rm amp}F_+^{15}(G-F_-)^{30}\bigr).
\end{equation}
Both terms concern the retained sub-law. The proof allows every omitted outcome to succeed.

\paragraph{Equivariant upper bound.}
For fixed weights, couple the block indicators to independent indicators of parameters \(h_w/C_w\), and write \(J^+\) for their sum. Then \(J^+\) dominates \(J\). By Lemma~\ref{lem:j_le_15}, full failure implies \(J\ge16\). For any integer \(j\ge0\), \(\mathbf 1_{j\ge16}\le\binom{j}{16}-16\mathbf 1_{j=17}\), with equality at \(j=16,17\). Both terms in the resulting upper bound are evaluated under the \emph{same} substituted law \(J^+\). The exact-count probability is computed in that law, since individual exact-count probabilities are not monotone in the block error rates. Integrating gives
\begin{equation}
 \label{eq:eq-upper}
 \Prb[D_{\mathrm{eq}}(m)]\ \le\
 \binom{46}{16}\Phi(F_+^{16}G^{30})
 -16\binom{46}{17}\Phi\bigl(F_+^{17}(G-F_+)^{29}\bigr)+p_{\mathrm{omit}} .
\end{equation}

\paragraph{Unmodified decoder with uniform message.}
Let the marked count for a noise realization be the number of size-16 subsets of failed blocks that touch a systematic position. The MDS projection property (Lemma~\ref{lem:mds}) gives \(N_m\Phi(F_-^{16}G^{30})\) as a lower bound on its expectation in the retained sub-law. When \(J=16\) the count is exactly the indicator of the required support condition. At \(J\ge17\) its contribution is at most \(\binom{J}{16}\le17\binom{J}{17}\). To bound the latter moment, mark 17 positions and select one of them independently of the bytes and noise. Conditional on the message and weights, the selected position has at most \(2h_w\) failure patterns for any byte, by \(\min(C_w,254p_{96})\le2h_w\) in the intermediate range and by the exact counts elsewhere. Integrating over the 16 remaining positions uses only 16-symbol MDS uniformity. This gives
\(\EE[\binom{J}{17};\mathrm{retained}]\le2\binom{46}{17}\Phi(F_+^{17}G^{29})\).
For a singular marked support of size 16, only the joint law of its 16 bytes is needed. Fix the others within this support, apply the averaged amplitude bound at the selected byte, and leave the 30 unmarked positions unconstrained. Subtracting these two upper bounds yields
\begin{equation}
 \label{eq:ref-mean-lower}
 \Prb[D_{\mathrm{ref}}(M)]
 \ \ge\ N_m\Phi(F_-^{16}G^{30})
 -34\binom{46}{17}\Phi(F_+^{17}G^{29})-N_m\Phi(F_{\rm amp}F_+^{15}G^{30}).
\end{equation}

\paragraph{Evaluation.}
Table~\ref{tab:eq-certificate} gives certified inputs. The verifier evaluates integer polynomials, doubling half-integer coefficients exactly and dividing by the relevant power of two. It integrates them with the retained Arb weight enclosures, keeps one omitted-mass budget in~\eqref{eq:eq-upper}, and tests the resulting directed endpoints with rational arithmetic. The comparison to \(2^{-127.9}\) raises the positive upper bound to the tenth power and compares with \(2^{-1279}\). The comparison by a factor of \(4.62\) uses the lower bound of Theorem~\ref{thm:fixed} and the new upper bound. This proves Theorem~\ref{thm:eq}.

\begin{table}[!htbp]
\centering
\small
\caption{Outward-rounded inputs for the full-failure certificates in
  \eqref{eq:eq-lower}--\eqref{eq:ref-mean-lower}.}
\label{tab:eq-certificate}
\begin{tabular}{@{}lr@{}}
\toprule
Quantity & Directed bound\\
\midrule
\(N_m\Phi(F_-^{16}(G-F_+)^{30})\) & \(\ge 2.3703318197459450\times10^{-40}\)\\
\(N_m\Phi(F_{\rm amp}F_+^{15}(G-F_-)^{30})\) & \(\le 1.0576384849001571\times10^{-41}\)\\
\(\binom{46}{17}\Phi(F_+^{17}(G-F_+)^{29})\) & \(\ge 1.5943362350059039\times10^{-42}\)\\
\(\binom{46}{16}\Phi(F_+^{16}G^{30})+p_{\mathrm{omit}}\) & \(\le 2.289607970092\times10^{-39}\)\\
\(N_m\Phi(F_-^{16}G^{30})\) & \(\ge 2.3996285735605186\times10^{-40}\)\\
\(17\binom{46}{17}\Phi(F_+^{17}G^{29})\) & \(\le 2.7397614157951236\times10^{-41}\)\\
\(N_m\Phi(F_{\rm amp}F_+^{15}G^{30})\) & \(\le 1.0686698528016485\times10^{-41}\)\\
\bottomrule
\end{tabular}
\end{table}

\section{Interpretation and Reproducibility}
\label{sec:interp}

\begin{corollary}[Worst-message failure under Model~2]
\label{cor:model2-delta}
For a decoder \(\mathsf{Dec}\), let \(\delta_{\mathrm{M2}}(\mathsf{Dec})
=\max_m \Prb_E[\mathsf{Dec}(\Enc(m)\oplus E)\ne m]\), where \(E\) has the common Model~2 law. For the unmodified reference decoder,
\[
 \delta_{\mathrm{M2}}(\Dec)
 \ \ge\ \Prb[D_{\mathrm{ref}}(m^*)]
 \ \ge\ 1.0463072273\times10^{-38}
 \ >\ 2^{-127}.
\]
For each decoder in the equivariant class of Theorem~\ref{thm:eq},
\[
 \delta_{\mathrm{M2}}(\operatorname{Dec}_{\mathrm{eq}})
 \ \le\ 2.264098590332\times10^{-39}
 \ <\ 2^{-127.9}.
\]
\end{corollary}

The first assertion uses the witness from Theorem~\ref{thm:fixed}. The second takes the maximum of the pointwise upper bound of Theorem~\ref{thm:eq}. This resolves the threshold comparison for full failure under Model~2 for the pinned reference decoder, the setting of the intermediate-event question in~\cite[\S\S6 and 8.2]{Certify2026}.

\paragraph{Scope.}
The numerical quantity \(\delta_{\mathrm{M2}}\) is a maximum for a common additive law. Definition~6.2.1 of HQC v5.1 instead averages a key-conditioned maximum for the actual PKE~\cite{HQCV51}. Proposition~\ref{prop:keywise} eliminates that maximum for the modified decoder at each key with message-independent encryption coins. Evaluating the resulting probability for the structured sampler remains open. KEM decapsulation also involves coin derivation and a ciphertext check. Its failure rate and the corresponding Fujisaki--Okamoto security bound require separate analysis~\cite{HQCV51,CFRG}. The numerical certificates use the HQC-1 block dimensions, repetition count, and outer radius. HQC-3 and HQC-5 require their own counts and outer-recovery certificates.

\paragraph{Related work.}
Bitzer et al.~\cite{Bitzer2025} introduce the hypergeometric Model~2 and analyze the fourth-round parameters using a fundamental decoding domain. Mesnard, Tillich, and Vasseur~\cite{Mesnard2026} analyze quasi-cyclic syndrome-weight distributions relevant to both HQC and BIKE. Annechini, Barenghi, and Pelosi~\cite{Annechini2026} develop a closed-form model for the decoding failure rate of HQC that accounts for dependence between coordinates of the error vector. The keywise conclusion for the modified PKE is the message-agnostic property studied by Drucker et al.\ for BIKE~\cite{DruckerBIKE}. HARE~\cite{HARE} and the alternate decoders studied by Bitzer et al.~\cite{Bitzer2026} use erasures or reliability information. The modification studied here retains hard decisions, the code parameters, and the reference outer decoding step.

\paragraph{Reproducibility.}
The ancillary files include the pinned input data, a standard-library checker, the live directed-arithmetic calculations, two Lean files, and a C prototype replay. The ancillary \texttt{README.md} gives the commands to run from the source root. The live checks use \texttt{python-flint==0.9.0} with FLINT~3.6.0. The Lean files use Lean~4.36.0 without Mathlib.
The base fast checker verifies the pinned tables against field powers, the witness ranks, the pairwise tie involution, the rational certificate, and six negative controls. Its 400 seeded within-radius recovery trials are diagnostics. The full checker recomputes the radial weight law, fixed-message dynamic programs, and average upper bound. The equivariant checker reproduces Table~\ref{tab:eq-certificate} and tests the final inequalities directly. The Berlekamp--Massey file formalizes the core over an abstract field, with the C correspondence checked separately. Two of its seven reported theorems use \texttt{Classical.choice}. The separate inner-equivariance file prints the axiom dependencies of its principal results. Lemma~\ref{lem:nonsingular16} describes the use of the Berlekamp--Massey proof.

The ancillary README gives the upstream commit and file hashes. With a checkout of the pinned public C tree, the included C replay applies the prototype patch in a temporary directory, compiles the full concatenated decoder, and tests the pointwise translation identity on 4,000 deterministic cases. The tests exercise ties, inputs on both sides of the outer correction radius, and synthetic binary noise. The mathematical identity applies for all inputs, and the Lean proofs cover the stated formal models. The finite C tests check functional behavior of the research prototype on the stated inputs. Failure-rate estimation, constant-time verification, and other side-channel validation are outside the scope of these tests.

\section*{Author Contributions}

The three co-authors contributed equally to the exploration. They reached consensus through successive rounds of proposals, review, and revision. J.B. developed the equivariant tie-breaking prototype and its companion Lean formalization. C.T., who works in cybersecurity, reviewed the mathematical arguments. A.D., a network engineer, optimized the reproducibility capsule.

\section*{AI Disclosure}

We used AI systems from OpenAI, Anthropic, Mistral, and Google to explore and formalize the mathematics, develop the scripts, and draft and revise the manuscript. We assigned exploratory and adversarial roles to separate model families and interleaved their work with local exact computation, executable checks, checkpointing, and explicit cross-checks. The collaboration drew on the co-authors' respective practices, Networked Heterogeneous Systems for Artificial Intelligence (A.D. and C.T.) and the Go Check Yourself (GCY) workflow (J.B.). The authors take full responsibility for the content of this manuscript.

\appendix
\section{Fixed-Message Certificate}
\label{app:fixed}

We give the block counts and directed arithmetic for Theorem~\ref{thm:fixed}. The notation $\mathcal A,\mathcal R,J,k_{\mathrm{msg}}$ is from Section~\ref{sec:fixed}.

\subsection{Counting Failures in One Block}
\label{sec:counts}

Write $C_w=\binom{384}{w}$. For a transmitted byte $b$ of rank $r=b\bmod128$, let $a(w,b)$ count the weight-$w$ noise supports that cause a decoding error. For $d\in\{96,97\}$ put
\[
 p_d(w)=\sum_{q=d}^{\min(w,192)}\binom{192}{q}\binom{192}{w-q}.
\]
A competitor whose difference from the transmitted word has support $T$ of size $192$ is at distance $w+192-2q$, where $q$ is the noise overlap with $T$. Each of the $r$ lower indices supplies two competitors that win this comparison for $q\ge96$. Each higher index supplies two that require $q\ge97$. Thus there are $n_{\mathrm{weak}}=2r$ weak and $n_{\mathrm{strict}}=254-2r$ strict comparisons. Failure is their union for $w<192$, since the full complement cannot win. Our bounds use $r$ alone and require no assumption that all bytes of rank $r$ have identical error counts.

\begin{lemma}[Block count enclosures]
\label{lem:counts}
The counts $a_{\mathrm{lo}}(w,r)$ and $a_{\mathrm{hi}}(w,r)$ constructed below satisfy
\[
 0\le a_{\mathrm{lo}}(w,r)\le a(w,b)\le a_{\mathrm{hi}}(w,r)\le C_w .
\]
They agree at zero for $w<96$ and at $C_w$ for $w\ge192$.
\end{lemma}
\begin{proof}
The minimum distance gives the first range. For $w>192$ the complement is closer. At $w=192$ the transmitted correlation is zero. Each sum of three received signs is odd, so the vector of these sums is nonzero. Invertibility of the Walsh transform gives a nonzero coefficient, and one of its two signs beats the transmitted word.

For $96\le w<192$, the differences are nonconstant affine functions on $\FF_2^7$, each repeated three times. Complementary supports cannot both reach overlap $96$. Two distinct nonzero linear parts are independent, giving four membership cells of size $96$. For thresholds $d,e$, write $P_{de}$ for the sum of $\prod_{i,j=0}^1\binom{96}{x_{ij}}$ over nonnegative cell counts totaling $w$ with $x_{11}+x_{10}\ge d$ and $x_{11}+x_{01}\ge e$. This counts the simultaneous wins.

\paragraph{Lower counts.}
Select $u\le n_{\mathrm{weak}}$ weak and $v\le n_{\mathrm{strict}}$ strict comparisons, taking complete complementary pairs first within each class. Put $h(t)=\binom t2-\lfloor t/2\rfloor$. The first two intersection sums are
\[
 S_1=u p_{96}+v p_{97},\qquad
 S_2=h(u)P_{96,96}+uvP_{96,97}+h(v)P_{97,97}.
\]
Here subscripts on $P$ separate the two thresholds and the argument $w$ is implicit. Each tested $S_1-S_2$ lower-bounds the union by Bonferroni. The routine \texttt{subset\_bonf2\_a\_wr\_lo} tries every $u$ with $v=0$ and selected positive $v$ (lines 616--644 of \texttt{hqc1\_primitives.py}). No optimality of that search is required.

For the full family $(u,v)=(n_{\mathrm{weak}},n_{\mathrm{strict}})$ and integer $k\ge1$, a support winning $t$ comparisons satisfies
\[
 2kt-2\binom t2\le k(k+1)\mathbf{1}_{t>0},
\]
since for $t>0$ the difference is $(t-k)(t-k-1)\ge0$. Summing and rounding up gives another lower count $\lceil(2kS_1-2S_2)/(k(k+1))\rceil$. When $S_1>0$ the verifier tests the positive integers within one of $1+\lfloor2S_2/S_1\rfloor$. Take the maximum of zero and all these lower counts, including the subset bounds, as $a_{\mathrm{lo}}$.

\paragraph{Upper counts.}
Take the minimum of $C_w$, the full $S_1$, and, for $w\le175$, a third-order Bonferroni bound for the larger union in which every threshold is $96$. Its first two sums are $254p_{96}$ and $4\binom{127}{2}P_{96,96}$. Only triples with three distinct linear parts contribute. There are $8\binom{127}{3}$ signed triples. Exactly $127\cdot126/6$ of the $\binom{127}{3}$ unsigned triples have linear parts summing to zero, since any two determine the third. Four sign choices give each constant sum in $\FF_2$. Thus $10{,}668$ triples have each parity and $2{,}645{,}664$ have independent linear parts.

For a set $V$ of membership patterns define $T(V)$ by summing $\prod_{v\in V}\binom{384/|V|}{x_v}$ over cell occupancies totaling $w$ with $\sum_{v:v_i=1}x_v\ge96$ for each of the three coordinates $i$. Affine uniformity gives equal cell sizes. For $V_0,V_1$ the even and odd parity classes in $V_*=\FF_2^3$, the third sum is
\[
 10{,}668\bigl(T(V_0)+T(V_1)\bigr)+2{,}645{,}664 T(V_*).
\]
Adding this to the first sum minus the second gives the claimed upper candidate. These are the four-cell and eight-cell counts in \texttt{hqc1\_primitives.py}, lines 531--592. In the eight-cell case the code groups by the first two bits and convolves counts for the third. The packing stride $200$ exceeds the largest combined third-bit count $96$ in the squared polynomial. This proves the bounds used at lines 647--676.
\end{proof}

\paragraph{Amplitude concentration.}
For any $96 \le w \le 165$ and block low-$7$-bit index $r = b \bmod 128$, any error pattern yielding a specific nonzero error byte requires a weight-$192$ competitor to suffer at least $96$ bit errors on its support (weight-$384$ complements cannot win for $w < 192$), so there are at most $p_{96}(w)$ vectors producing that amplitude, while at least $a_{\mathrm{lo}}(w, r)$ vectors cause block failure at rank $r$. Exhaustive encoding of $m^*$ confirms that \emph{all $46$ codeword bytes} (both the $30$ parity bytes and the $16$ message bytes) have low index $r \ge 108$ (minimum $r = 108$). Taking the exact rational maximum over $96 \le w \le 165$ and the $18$ distinct witness ranks $\{108,\dots,127\}\setminus\{109,111\}$ gives
\[
  \varepsilon_* \;:=\; \max_{\substack{96 \le w \le 165 \\ r \in \mathrm{ranks}(m^*)}} \frac{p_{96}(w)}{a_{\mathrm{lo}}(w, r)} \;\le\; 6.9353021630\times 10^{-3}.
\]
When a weak comparison is available, the lower-count search includes the one-comparison bound $p_{96}(w)>0$ throughout the witness range. The maximum occurs at $(w,r)=(165,108)$. Across all ranks with positive denominator the maximum is approximately $0.76772$ at $(97,0)$. At $(96,0)$ no comparison can win and the ratio is undefined.

\subsection{From Block Counts to the Certificate}
\label{sec:dp}

Let $G=(1+z)^{384}$ and $F_j^\pm=\sum_w a_{\pm}(w,r_j)z^w$, where $-$ denotes the lower count and $+$ the upper count from Lemma~\ref{lem:counts}. Write $\mathcal P$ and $\mathcal M$ for the parity and message positions. For a polynomial $f$ define
\[
 \mathcal W(f)=\sum_{u=5189}^{6944}\frac{\widetilde p_u}{\binom{17664}{u}}[z^u]f,
 \qquad
 T_d^\pm(\mathcal I)=[y^{\ge d}]\prod_{j\in\mathcal I}(G-F_j^\pm+yF_j^\pm),
\]
where $[y^{\ge d}]$ sums coefficients from degree $d$ onward. With exact counts the product counts supports by weight and number of failures. By \texttt{P-LAW-3}, conditional on block weights we can realize the independent failure indicators by comparing independent uniform random variables to the corresponding failure probabilities. Increasing a failure probability cannot decrease any indicator in this coupling. Thus $T_d^-$ and $T_d^+$ bound increasing tails coefficientwise, after summing over block weights. Capping a count at $d$ preserves its tail. Truncating $z$ above $6944$ preserves every coefficient used by $\mathcal W$.

\begin{proposition}[Certificate inequalities]
Set $p=p_{\mathrm{omit}}$ and $\mathcal I=\mathcal P\cup\mathcal M$. Upper bounds for $\Prb[J\ge d]$ are $U_d=\mathcal W(T_d^+(\mathcal I))+p$ for $d=16,17$. Define $K_0,K_{16}$ and a lower bound $L\le\Prb[\mathcal A]$ by
\begin{align*}
 K_0&=\mathcal W\!\left(T_{16}^+(\mathcal P)\prod_{j\in\mathcal M}(G-F_j^-)\right)+p,\\
 K_{16}&=\mathcal W\!\left(G^{30}\prod_{j\in\mathcal M}F_j^+\right)+p,\\
 L&=\max\{0,\mathcal W(T_{16}^-(\mathcal I))-K_0-K_{16}\}.
\end{align*}
With $F_j^{+,\mathrm{heavy}}$ the terms of $F_j^+$ of degree greater than $165$, an upper bound for at least $16$ heavy failures is
\[
 U_{\mathrm{bad}}=\mathcal W\!\left([y^{16}]\prod_{j\in\mathcal I}(G+yF_j^{+,\mathrm{heavy}})\right)+p.
\]
\end{proposition}
\begin{proof}
The retained terms have nonnegative mass. The omitted branches are selected by weights and intersection sizes, so permutation symmetry survives pruning. Their entire mass $p$ may be discarded for a lower bound or added for an upper bound.

The event $\mathcal A$ itself is not increasing. From $\{J\ge16\}$ remove the disjoint cases $k_{\mathrm{msg}}=0$ and $k_{\mathrm{msg}}=16$. The first requires at least $16$ parity failures and success at every message position. Upper success counts are $G-F_j^-$, giving $K_0$. The second leaves all parity positions unrestricted, giving $K_{16}$. Subtracting both upper bounds proves the inequality for $L$. Finally, marking any $16$ heavy failures and leaving every other block unrestricted counts an outcome with $h$ heavy failures $\binom h{16}$ times. This proves the last upper bound and explains the use of $G$ in unmarked factors. These products are evaluated in \texttt{verify\_separation.py}, lines 298--381.
\end{proof}

On $\mathcal A\cap\mathcal R$ with $J=16$, Lemma~\ref{lem:nonsingular16} forces singularity. If some failed block has weight at most $165$, condition as in Section~\ref{sec:singular-amplitude}. Lemma~\ref{lem:singular16} allows at most one value of the selected amplitude for which $H$ is singular. Its conditional probability is at most $\varepsilon_*$, so integrating over the covered cases gives at most $\varepsilon_* U_{16}$. Charging every remaining case in full gives
\[
 \Prb[\mathcal A\cap\mathcal R]\le B_{\mathrm{rec}}:=U_{17}+U_{\mathrm{bad}}+\varepsilon_* U_{16},
 \qquad
 \Prb[D]\ge\Prb[\mathcal A]-\Prb[\mathcal A\cap\mathcal R]\ge L-B_{\mathrm{rec}}.
\]
Thus $\Prb[\mathcal R\mid\mathcal A]\le B_{\mathrm{rec}}/L$ when $L>0$. Table~\ref{tab:fixed_cert} rounds each input in the conservative direction before combining them.

\begin{table}[ht]
\centering
\footnotesize
\setlength{\tabcolsep}{4pt}
\caption{Exact outward-rounded fixed-message certificate inputs and derived bounds.}
\label{tab:fixed_cert}
\begin{tabular}{@{}llr@{}}
\toprule
Quantity & Meaning & Certified bound \\
\midrule
$L$ & Lower bound on $\Prb[\mathcal A]$, $\mathcal A = \{J \ge 16,\, 1 \le k_{\mathrm{msg}} \le 15\}$ & $\ge 1.07036768692966492763\times 10^{-38}$ \\
$U_{16}$ & Upper bound on $\Prb[J \ge 16]$ & $\le 3.0890373223\times 10^{-38}$ \\
$U_{17}$ & Upper bound on $\Prb[J \ge 17]$ & $\le 2.6369392108\times 10^{-41}$ \\
$U_{\mathrm{bad}}$ & Upper bound on $\ge 16$ failed blocks of weight $> 165$ & $\le 1.1310494466\times 10^{-45}$ \\
$\varepsilon_*$ & Upper bound on conditional amplitude concentration & $\le 6.9353021630\times 10^{-3}$ \\
\midrule
$B_{\mathrm{rec}}$ & $U_{17} + U_{\mathrm{bad}} + \varepsilon_* U_{16}$ & $\le 2.4060459539\times 10^{-40}$ \\
$R$ & Conditional recovery bound $B_{\mathrm{rec}} / L$ & $\le 2.2478687\,\%$ \\
$\Prb[D \mid M = m^*]$ & Lower bound $L - B_{\mathrm{rec}}$ & $\ge 1.0463072273\times 10^{-38}$ \\
\bottomrule
\end{tabular}
\end{table}

Exact rational cross-multiplication in \texttt{anc/verify\_separation.py} confirms Theorem~\ref{thm:fixed}.

\end{document}